%% file: main.tex
\documentclass[sigplan,10pt,nonacm]{acmart}
\setcopyright{none}
\renewcommand\footnotetextcopyrightpermission[1]{}
\input{latex/preamble-common}

\usepackage{amsthm}

\newtheorem{theorem}{Theorem}
\newtheorem{proposition}{Proposition}
\newtheorem{lemma}{Lemma}
\title{End-to-End Verified Polyhedral Compilation}
\input{authors}

\begin{document}


\input{sections/abstract}

\maketitle

\section{Introduction}
\input{sections/introduction}

\section{Background}
\label{sec:semantics}
\input{sections/semantics}

\section{Verified Loop Extraction}\label{sec:front-end}
\input{sections/source-to-midpoint}

\section{Verified Transformation Validators}\label{sec:tiling}
\input{sections/tiling}

\section{Verified Loop Generation}\label{sec:target-completion}
\input{sections/target-completion}

\section{End-to-End Correctness}\label{sec:end-to-end}
\input{sections/end-to-end}

\section{Evaluation}\label{sec:evaluation}
\input{sections/evaluation}

\section{Related Work}\label{sec:related-work}
\input{sections/related-work}

\section{Conclusion}
\input{sections/conclusion}

\section*{AI Use}
\input{sections/ai-use}

\clearpage
\balance
\bibliographystyle{ACM-Reference-Format}
\begingroup
\interlinepenalty=10000
\bibliography{references}
\endgroup

\end{document}

%% file: latex/preamble-common.tex
\usepackage{amsmath,mathtools}
\usepackage{stmaryrd}
\usepackage{booktabs}
\usepackage{array}
\usepackage{enumitem}
\usepackage{listings}
\usepackage{placeins}
\usepackage{xcolor}
\usepackage{xurl}
\usepackage{tikz}
\usepackage{subcaption}
\usepackage{adjustbox}
\usetikzlibrary{arrows.meta,calc,positioning,decorations.pathreplacing,fit,backgrounds}

\input{latex/macros}

\input{figures/figure-styles}

\newcolumntype{L}[1]{>{\raggedright\arraybackslash}p{#1}}
\newcommand{\ObsEq}{\mathrel{\simeq}}
\newcommand{\PolCertName}{PolCert}
\newcommand{\PolCert}{\textsf{\PolCertName}}

\lstdefinestyle{polcertprogram}{
  basicstyle=\ttfamily\footnotesize,
  keywordstyle=\bfseries,
  morekeywords={for,parallel,do},
  columns=fullflexible,
  keepspaces=true,
  mathescape=true,
  frame=tb,
  rulecolor=\color{black},
  backgroundcolor=\color{white},
  framesep=4pt,
  numbers=left,
  numberstyle=\scriptsize\color{black!60},
  numbersep=7pt,
  xleftmargin=1.5em,
  framexleftmargin=1.2em,
  xrightmargin=2pt,
  aboveskip=6pt,
  belowskip=5pt,
  captionpos=b,
  showstringspaces=false,
  tabsize=2
}

%% file: latex/macros.tex
\newcommand{\blk}[1]{\tikz[baseline=(blk.base)]\node[circle,draw,inner sep=0pt,minimum size=0.43cm,font=\scriptsize\bfseries] (blk) {\uppercase\expandafter{\romannumeral #1}};}
\newcommand{\figrank}[1]{\tikz[baseline=(n.base)]\node[circle,draw=black!65,
  line width=0.35pt,minimum size=9.5pt,inner sep=0pt,
  font=\fontsize{7}{8}\selectfont](n){#1};}

\newcommand{\Refines}{\ensuremath{\mathrel{\preceq}}}

%% file: figures/figure-styles.tex
\tikzset{
  pc flow/.style={-{Stealth[length=2.1mm,width=1.35mm]},
    draw=black,line width=0.55pt},
  pc proof/.style={-{Stealth[length=2.2mm,width=1.45mm]},
    draw=black,line width=0.8pt},
  pc guide/.style={draw=black!55,dashed,line width=0.45pt},
  pc heading/.style={font=\scriptsize\bfseries,align=center},
  pc label/.style={font=\scriptsize,align=center},
  pc note/.style={font=\scriptsize,align=left},
  pc tiny/.style={font=\tiny,align=center},
  pc stage/.style={draw=black,fill=white,rounded corners=1.4mm,
    line width=0.65pt,minimum width=1.72cm,minimum height=0.92cm,
    inner xsep=2.4pt,inner ysep=2.6pt,font=\scriptsize,align=center},
  pc pipeline stage/.style={draw=black,fill=white,rounded corners=1.4mm,
    line width=0.65pt,minimum width=2.40cm,minimum height=0.82cm,
    text width=2.10cm,inner xsep=3pt,inner ysep=2.4pt,
    font=\footnotesize,align=center},
  pc optimizer rail/.style={draw=black,dashed,fill=black!3,
    rounded corners=1.4mm,line width=0.55pt,minimum width=9.15cm,
    minimum height=0.72cm,inner xsep=3pt,inner ysep=2pt,
    font=\footnotesize,align=center},
  pc endpoint/.style={font=\scriptsize,align=center},
  pc pass/.style={-{Stealth[length=2.0mm,width=1.25mm]},
    draw=black,line width=0.6pt},
  pc program label/.style={font=\scriptsize,align=center,fill=white,
    inner sep=0.6pt},
  pc untrusted/.style={draw=black,dashed,fill=black!3,rounded corners=1.4mm,
    line width=0.55pt,minimum height=0.76cm,inner xsep=3pt,inner ysep=2pt,
    font=\scriptsize,align=center},
  pc proposal/.style={-{Stealth[length=1.8mm,width=1.15mm]},draw=black!65,
    dashed,line width=0.5pt},
  pc proposal label/.style={font=\tiny,align=center,fill=white,inner sep=0.5pt},
  pc certificate flow/.style={-{Stealth[length=1.8mm,width=1.15mm]},draw=black,
    line width=0.55pt},
  pc certificate label/.style={font=\tiny,align=left,fill=white,inner sep=0.5pt},
  pc point/.style={circle,fill=black,inner sep=0pt,minimum size=1.2pt},
  pc inner tile/.style={draw=black,line width=0.65pt},
  pc outer tile/.style={draw=black,line width=1.25pt},
  pc dep/.style={-{Stealth[length=1.5mm,width=1.0mm]},draw=black!70,
    line width=0.55pt}
}

%% file: authors.tex
\makeatletter\let\@ACM@checkaffil\relax\makeatother

\author{Xuyang Li}
\authornote{Contact: li5274@purdue.edu}
\affiliation{\institution{Purdue University}}

\author{Minghai Lu}
\affiliation{\institution{Purdue University}}

\author{Siyu Chen}
\affiliation{\institution{Purdue University}}

\author{Jiahao Xia}
\affiliation{\institution{University of Maryland}}

\author{Annabelle Sujun Tang}
\affiliation{\institution{UCSD}}

\author{Weiyi Chen}
\affiliation{\institution{Purdue University}}

\author{Jingbo Wang}
\affiliation{\institution{Purdue University}}

%% file: sections/abstract.tex
\begin{abstract}
Polyhedral compilation optimizes affine loop nests for data locality and parallelism. It represents a loop nest as a polyhedral program whose affine constraints describe instruction instances and their dependences.
This representation provides a uniform way to compose loop transformations that are difficult to express directly on loop trees.
Ensuring that these transformations preserve program semantics remains challenging.
Prior work has verified affine scheduling and loop code generation in isolation, leaving essential transformations such as tiling outside the scope of those guarantees.

We present \PolCert{}, the first end-to-end verified polyhedral compiler for affine loop nests.
 Its main contribution is a set of formally
verified validators for transformations of polyhedral programs, including
index-set splitting, tiling, and parallelization.
Through structural checks and polyhedral emptiness tests, the validators establish that the transformed polyhedral program is semantically equivalent to the original.
By composing these validators with verified loop extraction and code generation,
\PolCert{} guarantees the correctness of the full compilation pipeline.
On PolyBench/C and additional kernels, \PolCert{} retains 95.8\% of the optimizations of $\mathsf{Pluto}$, a
state-of-the-art polyhedral optimizer, with a median compilation overhead of 0.7\,s. It also prevents 13 miscompilations we found in $\mathsf{Pluto}$. The source code is available at \url{https://github.com/verif-scop/PolCert}.
\end{abstract}

%% file: sections/introduction.tex
Loop transformations can improve program performance by increasing data locality and exposing parallelism. Polyhedral compilation provides a systematic framework for applying these transformations to affine loop nests.
Its applications include numerical computing~\citep{bandishti2012stencil}, image-processing pipelines~\citep{ragankelley2018halide}, machine-learning compilers~\citep{vasilache2018tensorcomprehensions,baghdadi2019tiramisu,zhao2021akg}, and FPGA high-level synthesis~\citep{zhang2024pom}.

\begin{figure*}[t]
\centering
\begin{adjustbox}{max width=\textwidth}
\input{figures/compiler-pipeline}
\end{adjustbox}
\caption{A typical pipeline of polyhedral compilation, where boxes are verified
passes. Gray boxes are reused from prior work, and $+$ marks our extension.
Dashed arrows lie outside the verified compiler.}
\Description{The top row shows the compilation pipeline: C or Fortran, a loop
program, extraction into a polyhedral program that carries a self-loop of
verified transformations, loop generation back to a loop program, and C or
Fortran. The bottom row expands the transformations: index-set splitting,
affine scheduling, tiling, post-tiling affine scheduling, and parallelization,
each with its validator. Blocks are numbered, the affine blocks and loop
generation are gray as reused from prior work, and loop generation carries a
plus for its extension with parallel loops. Dashed arrows lie outside the
verified compiler.}
\label{fig:compiler-pipeline}
\end{figure*}
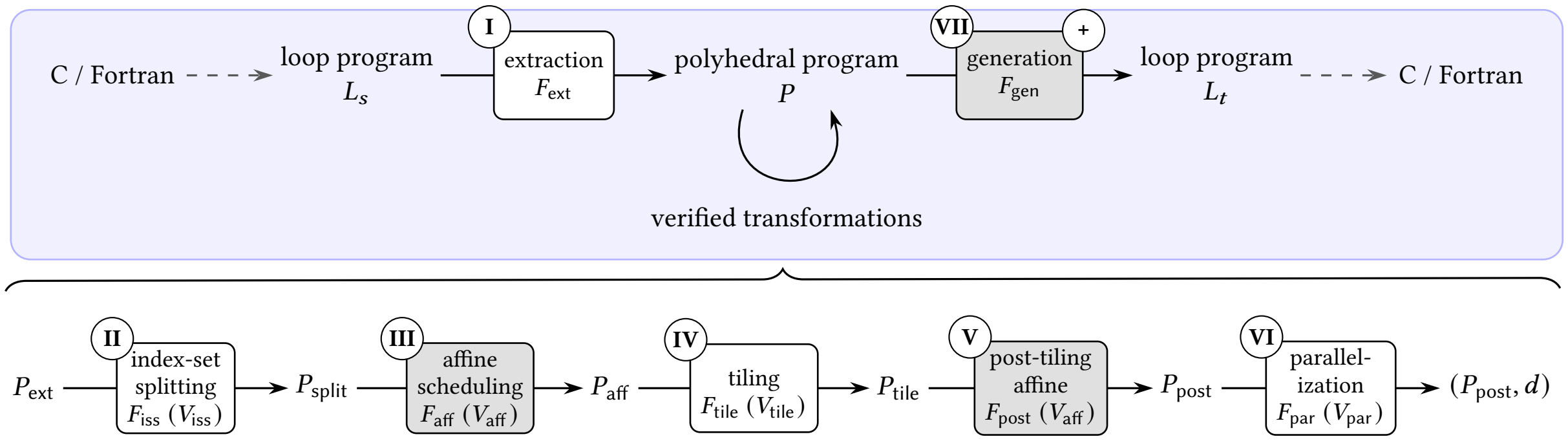

As Figure~\ref{fig:compiler-pipeline} shows, the compiler first translates the C source into a loop program $L_s$ and then extracts a polyhedral program $P$ from $L_s$. In $P$, integer points in polyhedra represent individual instruction instances, affine schedules assign each instance a timestamp that determines its place in the execution order, and affine relations describe dependences between instances~\citep{bondhugula2008pluto}. This representation lets the compiler analyze dependences at the level of individual instances and compose loop transformations such as interchange and tiling.

\looseness=-1 The optimizer transforms $P$ into an optimized polyhedral program
$P_{\mathsf{post}}$, from which the code generator produces the target
loop program $L_t$ (Figure~\ref{fig:compiler-pipeline}). Like other loop optimizers, polyhedral optimizers are
difficult to implement correctly because they rely on complex analyses and
transformations~\citep{livinskii2023fuzzing,suo2025desil,wu2025optimization}.
For example, if dependence analysis misses a dependence between two
instruction instances, the optimizer may reorder them in a way that changes
the program's result.

We address the formal verification of polyhedral compilation,
following CompCert's approach of combining proved compiler passes
with verified validators that check untrusted optimization results for
equivalence~\citep{leroy2009compcert,tristan2008scheduling,
rideau2010regalloc}.
This design keeps optimization flexible while preserving a formal
correctness guarantee.
Polyhedral compilation is well suited to this approach because it has two
kinds of passes that call for different verification methods. Passes with fixed
algorithms, such as extraction and code generation, admit direct
verification. Optimization passes, in contrast, may come from any
optimizer, programmer, or language model. Without their source code, direct
verification is infeasible, and the standard approach is to apply verified
validators.

\looseness=-1 Prior work has verified one component of each kind: a
validator for affine scheduling~\citep{li2024affine}, which reorders instances
(\blk{3} and \blk{5} in Figure~\ref{fig:compiler-pipeline}), and a
generator of sequential loops from polyhedral
programs~\citep{courant2021verified} (\blk{7}).
A typical end-to-end compiler also requires
verified extraction (\blk{1}), validators for
index-set splitting (ISS)~\citep{griebl1999oniss}
(\blk{2}), tiling (\blk{4}), and
parallelization~\citep{bondhugula2008pluto}
(\blk{6}), generation of parallel
loops (\blk{7}), and a theorem that composes these stages. These
transformations are more demanding than affine scheduling: ISS
partitions instruction domains into copies, tiling introduces new
coordinates, and parallelization replaces sequential execution with
interleaving. Their validators must account for these changes, remain
decidable by polyhedral reasoning, and still accept the transformations
optimizers produce. However, verified validators for these loop transformations are
still missing.

\looseness=-1 To bridge this gap, we present \PolCert{}, to our knowledge the first end-to-end verified
polyhedral compiler for affine loop nests, mechanized in Rocq. \PolCert{}
guarantees that, for every successful
compilation, each terminating execution of the compiled program corresponds to
an execution of the unoptimized source program with an equivalent final state.
On Polybench/C, \PolCert{} retains $95.8\%$ of Pluto's~\citep{bondhugula2008pluto} optimizations  except 14 parallelization cases, with a
median extra compilation time of 0.7\,s, and it avoids 13
miscompilations we found in Pluto. Our contributions are:
\begin{itemize}[nosep,leftmargin=1.6em]\clubpenalty=0 \widowpenalty=0
\item We develop validation algorithms for polyhedral transformations, including
index-set splitting, tiling, and parallelization. Our tiling validator
supports rectangular, diamond, and two-level
tiling~\citep{bondhugula2017diamond,renganarayana2007multilevel}.
\item We mechanize the correctness proofs for loop extraction, the validators, and our extension of the loop generator to support parallel loops.
Our development adds approximately 80{,}000 lines of Rocq code on top of
CompCert, VPL~\citep{boulme2018vpl}, and the existing validator and generator.
\item We evaluate \PolCert{} with $\mathsf{Pluto}$~\citep{bondhugula2008pluto},
a state-of-the-art polyhedral compiler, on loop kernels from
PolyBench/C~\citep{pouchet2012polybench}. \PolCert{} compiles 95.8\% of
Pluto's optimizations with its correctness guarantee and modest compilation
overhead.
\end{itemize}

%% file: figures/compiler-pipeline.tex
\tikzset{
  pc program node/.style={font=\footnotesize,align=center,inner sep=2pt},
  pc source text/.style={font=\footnotesize,align=center},
  pc outside/.style={-{Stealth[length=2.0mm,width=1.25mm]},draw=black!65,
    dashed,line width=0.6pt},
  pc transformation/.style={draw=black,rounded corners=1mm,fill=white,
    line width=0.5pt,font=\scriptsize,align=center,inner xsep=3pt,
    inner ysep=2pt,minimum height=0.9cm},
  pc reused/.style={fill=black!12},
  pc badge/.style={circle,draw=black,fill=white,inner sep=0pt,
    minimum size=0.43cm,font=\scriptsize\bfseries},
  pc block id/.style={circle,draw=black,fill=white,inner sep=0pt,
    minimum size=0.43cm,font=\scriptsize\bfseries},
  pc expand/.style={draw=black!45,dashed,line width=0.45pt}
}
\begin{tikzpicture}[x=1cm,y=1cm]
  \node[pc source text] (c1) at (1.3,0) {C / Fortran};
  \node[pc program node] (lp1) at (3.8,0) {loop program\\$L_s$};
  \node[pc program node] (poly) at (8.2,0) {polyhedral program\\$P$};
  \node[pc program node] (lp2) at (12.6,0) {loop program\\$L_t$};
  \node[pc source text] (c2) at (15.1,0) {C / Fortran};

  \draw[pc outside] (c1) -- (lp1);
  \draw[pc pass] (lp1) -- (poly)
    node[midway,pc transformation] (ext) {extraction\\$F_{\mathsf{ext}}$};
  \node[pc block id,anchor=south east] at ($(ext.north west)+(0.12,-0.12)$) {I};
  \draw[pc pass] (poly) -- (lp2)
    node[midway,pc transformation,pc reused] (gen)
      {generation\\$F_{\mathsf{gen}}$};
  \node[pc badge] at (gen.north east) {+};
  \node[pc block id,anchor=south east] at ($(gen.north west)+(0.12,-0.12)$) {VII};
  \draw[pc outside] (lp2) -- (c2);

  \draw[pc pass] ($(poly.south)+(-0.45,0)$)
    .. controls +(-0.3,-0.95) and +(0.3,-0.95) .. ($(poly.south)+(0.45,0)$);
  \node[pc program node] (p0) at (0.5,-3.2) {$P_{\mathsf{ext}}$};
  \node[pc program node] (p1) at (3.45,-3.2) {$P_{\mathsf{split}}$};
  \node[pc program node] (p2) at (6.4,-3.2) {$P_{\mathsf{aff}}$};
  \node[pc program node] (p3) at (9.35,-3.2) {$P_{\mathsf{tile}}$};
  \node[pc program node] (p4) at (12.3,-3.2) {$P_{\mathsf{post}}$};
  \node[pc program node] (p5) at (15.5,-3.2) {$(P_{\mathsf{post}},d)$};

  \draw[pc pass] (p0) -- (p1) node[midway,pc transformation] (b2)
    {index-set\\splitting\\$F_{\mathsf{iss}}\,(V_{\mathsf{iss}})$};
  \draw[pc pass] (p1) -- (p2) node[midway,pc transformation,pc reused] (b3)
    {affine\\scheduling\\$F_{\mathsf{aff}}\,(V_{\mathsf{aff}})$};
  \draw[pc pass] (p2) -- (p3) node[midway,pc transformation] (b4)
    {\\tiling\\$F_{\mathsf{tile}}\,(V_{\mathsf{tile}})$};
  \draw[pc pass] (p3) -- (p4) node[midway,pc transformation,pc reused] (b5)
    {post-tiling\\affine\\$F_{\mathsf{post}}\,(V_{\mathsf{aff}})$};
  \draw[pc pass] (p4) -- (p5) node[midway,pc transformation] (b6)
    {parallel-\\ization\\$F_{\mathsf{par}}\,(V_{\mathsf{par}})$};

  \foreach \bx/\bn in {b2/II,b3/III,b4/IV,b5/V,b6/VI}{
    \node[pc block id,anchor=south east] at ($(\bx.north west)+(0.12,-0.12)$) {\bn};
  }

  \node[font=\footnotesize] (vt) at (8.2,-1.45) {verified transformations};

  \begin{scope}[on background layer]
    \node[fit={(c1) (c2) (ext) (gen) (poly) (vt)},
      inner xsep=8pt,inner ysep=6pt,rounded corners=2mm,fill=blue!6,
      draw=blue!30,line width=0.5pt] {};
  \end{scope}

  \draw[decorate,decoration={brace,amplitude=6pt},line width=0.6pt]
    ($(p0.north west)+(0,0.8)$) -- ($(p5.north east)+(0,0.8)$);
\end{tikzpicture}

%% file: sections/semantics.tex
Polyhedral compilation transforms loops. We therefore describe programs in two
representations, loop programs (Section~\ref{sec:loop-programs}) and polyhedral
programs (Section~\ref{sec:polyhedral-programs}), which both execute lists of
instruction instances, and then define the compilation pipeline between them
(Section~\ref{sec:polyhedral-compilation}) and its correctness
(Section~\ref{sec:component-correctness}).

\subsection{Loop Programs}
\label{sec:loop-programs}

Loop programs follow the syntax of classic imperative languages, which combine
instructions by sequencing, guards, and loops:
\[
\begin{aligned}
 \kappa ::= {}& \mathsf{seq}\mid\mathsf{par},\\
 L ::= {}& \iota(\vec e)\mid L;L\mid
   \mathsf{if}\ g\ \mathsf{then}\ L\\
 &\mid \mathsf{for}^{\kappa}\ i\in[e_\ell,e_u)\
      \mathsf{do}\ L .
\end{aligned}
\]
Each loop has a mode $\kappa$, sequential or parallel, and, for simplicity,
iterates with step $1$ over a half-open interval. An instruction
$\iota(\vec e)$ takes affine expressions $\vec e$ as arguments, and
Section~\ref{sec:instruction-semantics} defines its execution. An affine
expression $e$ is built from the parameters and enclosing iterators, such as
$2i+N-1$, and denotes an affine function of them: a constant plus integer
multiples of the variables. A guard $g$ is a conjunction of affine
inequalities, that is, of comparisons between affine expressions.

\subsubsection{Instruction Semantics}
\label{sec:instruction-semantics}

Our formalization is parameterized by an instruction language $\mathcal I$
for loop bodies~\citep{li2024affine}. An instruction
$\iota\in\mathcal I$ together with evaluated arguments $\vec v$ forms an
\emph{instruction instance}, written $\iota(\vec v)$. The arguments are
integers, including iterator and parameter values.
The language supplies a state space $\Sigma$ and a state equivalence
$\ObsEq$. Instruction execution is given by
the judgment
\[
 \langle\iota(\vec v),\sigma\rangle\Downarrow_{\mathcal I}^{R,W}\sigma'.
\]
This judgment executes the instance from state $\sigma$ to state $\sigma'$.
It exposes the sets $R$ and $W$ of memory cells that the execution reads
and writes, its accesses, and we omit them when they are not needed.

Let $\pi$ be a finite list of instruction instances, with $\epsilon$ for
the empty list, $u::\pi$ for a list with first instance $u$ and tail
$\pi$, and $[u_1,\ldots,u_n]$ for $u_1::\cdots::u_n::\epsilon$.
List execution composes instruction executions:
\[
 \frac{\sigma\ObsEq\sigma'}{\langle\epsilon,\sigma\rangle\Downarrow_{\mathcal I}\sigma'}
 \qquad
 \frac{\langle u,\sigma\rangle\Downarrow_{\mathcal I}\sigma_1
       \quad
       \langle\pi,\sigma_1\rangle\Downarrow_{\mathcal I}\sigma'}{\langle u::\pi,\sigma\rangle\Downarrow_{\mathcal I}\sigma'}.
\]
Write $\pi_1\mathbin{+\!\!+}\pi_2$ for concatenation. For a finite family of lists
$(\pi_q)_{q\in Q}$, $\mathsf{Shuffle}((\pi_q)_{q\in Q})$ is the set of
interleavings that use every element once and preserve each list's
internal order.
For example, the shuffle of $ab$ and $c$ is $\{abc,acb,cab\}$.
List positions distinguish repeated executions of
\mbox{identical instances}.

Two instruction instances are \emph{permutable} when executing them in
either order gives matching results.
Let $\mathsf{NA}_{\mathcal I}(\sigma)$ be the instruction interface's
non-aliasing condition, which requires the program's variables and arrays to
be disjoint. We define
\begin{equation}
\begin{aligned}
 u\bowtie v\ \Longleftrightarrow\
 &\forall(a,b)\in\{(u,v),(v,u)\}.\ \forall\sigma,\sigma'.\\
 &\mathsf{NA}_{\mathcal I}(\sigma)\land
   \langle[a,b],\sigma\rangle\Downarrow_{\mathcal I}\sigma'\\
 &\quad\Longrightarrow
   \exists\sigma''.\
   \langle[b,a],\sigma\rangle\Downarrow_{\mathcal I}\sigma''
   \land\sigma'\ObsEq\sigma''.
\end{aligned}
\label{eq:permutable}
\end{equation}
The interface requires instruction execution to respect $\ObsEq$ and preserve
non-aliasing, allowing permutable instances to be exchanged within longer
executions. Two instances are permutable in particular when neither
writes a cell that the other reads or writes, which
Section~\ref{sec:polyhedral-programs} states as Bernstein's condition over
access summaries.

\subsubsection{Loop Semantics}

We omit $\mathsf{seq}$ when writing sequential loops.
Source loops are sequential. Generated loops admit both modes $\kappa$ (i.e., $\mathsf{seq}$ and $\mathsf{par}$)
and extend expressions with constant division, remainder,
and min/max.
Loop bounds and index expressions use mathematical integers; their interpretation
with fixed-width integers assumes overflow-free evaluation. The instruction
language determines the arithmetic on data in $\sigma$.

\looseness=-1 Program~\ref{prog:running-source} is a three-point stencil for $T>1$ and
$N>2$: each update computes a cell from its three neighbors in the
preceding row. The initial row and the boundary columns of $A$ are inputs, and
all other cells are computed.
\begin{lstlisting}[style=polcertprogram,
  caption={Three-point stencil.},
  label={prog:running-source}]
for $t\in[1,T)$ do
  for $i\in[1,N-1)$ do
    $A[t,i]\gets A[t-1,i-1]+A[t-1,i]+A[t-1,i+1]$
\end{lstlisting}
The assignment is the instruction $\iota(t,i)$.

\looseness=-1 An environment $\rho$ maps parameter and iterator names to integers.
Write $\llbracket e\rrbracket_\rho$ for evaluation under $\rho$, applied
componentwise to tuples $\vec e$, $\llbracket g\rrbracket_\rho$ for the truth
value of a guard, and $\rho\{i\mapsto q\}$ for the update that maps $i$ to $q$
and preserves the other bindings.
The judgment $\langle L,\rho\rangle\Downarrow_{\mathit{tr}}\pi$ specifies
the instruction lists admitted by $L$ under $\rho$.
An instruction contributes its evaluated instance, sequencing
concatenates the two lists, and a guard admits the lists of its body when
it holds:
\[
\begin{gathered}
 \frac{\vec v=\llbracket\vec e\rrbracket_\rho}{\langle\iota(\vec e),\rho\rangle\Downarrow_{\mathit{tr}}
         [\iota(\vec v)]}
 \qquad
 \frac{\langle L_1,\rho\rangle\Downarrow_{\mathit{tr}}\pi_1
       \quad
       \langle L_2,\rho\rangle\Downarrow_{\mathit{tr}}\pi_2}{\langle L_1;L_2,\rho\rangle\Downarrow_{\mathit{tr}}
         \pi_1\mathbin{+\!\!+}\pi_2}
 \\[0.6em]
 \frac{\llbracket g\rrbracket_\rho=\mathsf{true}
       \quad
       \langle L,\rho\rangle\Downarrow_{\mathit{tr}}\pi}{\langle\mathsf{if}\ g\ \mathsf{then}\ L,\rho\rangle
         \Downarrow_{\mathit{tr}}\pi}
 \qquad
 \frac{\llbracket g\rrbracket_\rho=\mathsf{false}}{\langle\mathsf{if}\ g\ \mathsf{then}\ L,\rho\rangle
         \Downarrow_{\mathit{tr}}\epsilon}
\end{gathered}
\]

At iteration $q$, the entire body admits a list $\pi_q$, including the
instances executed by its nested loops. Sequential loops concatenate
these body lists in iteration order:
\begin{equation}
\frac{\begin{gathered}
 a=\llbracket e_\ell\rrbracket_\rho
 \quad b=\llbracket e_u\rrbracket_\rho\\
 \forall q\in[a,b).\
   \langle L,\rho\{i\mapsto q\}\rangle\Downarrow_{\mathit{tr}}\pi_q\\
 \pi=\pi_a\mathbin{+\!\!+}\cdots\mathbin{+\!\!+}\pi_{b-1}
 \end{gathered}}{\langle\mathsf{for}\ i\in[e_\ell,e_u)\
    \mathsf{do}\ L,\rho\rangle\Downarrow_{\mathit{tr}}\pi}.
\label{eq:loop-sequences}
\end{equation}
Parallel loops admit order-preserving interleavings:
\[
\frac{\begin{gathered}
 a=\llbracket e_\ell\rrbracket_\rho
 \quad b=\llbracket e_u\rrbracket_\rho\\
 \forall q\in[a,b).\
   \langle L,\rho\{i\mapsto q\}\rangle\Downarrow_{\mathit{tr}}\pi_q\\
 \pi\in\mathsf{Shuffle}((\pi_q)_{a\leq q<b})
 \end{gathered}}{\langle\mathsf{for}^{\mathsf{par}}i\in[e_\ell,e_u)\
    \mathsf{do}\ L,\rho\rangle\Downarrow_{\mathit{tr}}\pi}.
\]
Interleaving whole instances over one shared state models instructions as
atomic and memory as sequentially consistent. Polyhedral compilers run a loop
in parallel only when its iterations carry no
dependence~\citep{bondhugula2008pluto}, so such loops are data-race-free and,
by DRF-SC~\citep{adve1990weakordering,boehm2008cppmodel}, their OpenMP
execution behaves as in this semantics.
An empty iteration interval admits $\epsilon$ in either mode.

For Program~\ref{prog:running-source} with $T=3,N=4$, the inner loop
produces one list for each value of $t$, $\pi_1=[\iota(1,1),\iota(1,2)]$
and $\pi_2=[\iota(2,1),\iota(2,2)]$, and the program admits
$\pi=\pi_1\mathbin{+\!\!+}\pi_2$.
Executing an admitted list gives big-step loop semantics:
\begin{equation}
\frac{\langle L,\rho\rangle\Downarrow_{\mathit{tr}}\pi
      \quad
      \langle\pi,\sigma\rangle\Downarrow_{\mathcal I}\sigma'}{\langle L,\rho,\sigma\rangle
        \Downarrow_{\mathit{loop}}\sigma'}.
\label{eq:loop-semantics}
\end{equation}
\looseness=-1 At program level, the initial state $\sigma$ determines the initial
environment $\rho_0$, which maps each parameter to its value, and $L$ executes
under $\rho_0$. Write $\llbracket L\rrbracket$ for the resulting state relation.

\subsection{Polyhedral Programs}
\label{sec:polyhedral-programs}

\looseness=-1 A polyhedral program is a finite list
$P=[I_1,\ldots,I_m]$ of \emph{polyhedral instructions}. Each polyhedral
instruction $I$ equips an instruction $\iota(\vec e)$ with a
\emph{domain} and a \emph{schedule}.
The domain $D_I$ is an integer polyhedron defined by affine inequalities
over parameters and enclosing iterators. Given an
initial environment $\rho_0$,
a point $\vec p\in D_I$ is an integer vector of iterator values.
Extending $\rho_0$ with these components, assigned to their variable
names, gives the environment $\rho$ for the instruction instance
$\iota(\llbracket\vec e\rrbracket_\rho)$.
An affine schedule $\theta_I$ assigns each point an integer tuple
$\theta_I(\vec p)$ called a \emph{timestamp}.
Timestamps are implicitly padded with trailing zeros to a common dimension
and are \mbox{ordered lexicographically}, with $\prec$ the strict order.

For Program~\ref{prog:running-source}, the single polyhedral instruction $I$ equips $\iota(t,i)$ with the
following domain and schedule:
\[
 D_I=\{(t,i)\mid 1\leq t<T,\ 1\leq i<N-1\},
 \quad \theta_I(t,i)=(t,i).
\]
Each point $(t,i)$ contributes the instance $\iota(t,i)$.
The schedule orders these updates first by $t$, then by $i$.

For each polyhedral instruction $I$ and point $\vec p\in D_I$, evaluate the arguments
$\vec e$ of its instruction
under the environment determined by $\vec p$.
Collecting the resulting instances across $P$ in nondecreasing timestamp order
gives an instruction list $\pi$. Write $\mathsf{Order}_{\rho_0}(P,\pi)$ for this
relation. Equal timestamps permit either order.
Executing such a list defines the \mbox{polyhedral semantics~\citep{courant2021verified}}:
\begin{equation}
\frac{\mathsf{Order}_{\rho_0}(P,\pi)
      \quad
      \langle\pi,\sigma\rangle
        \Downarrow_{\mathcal I}\sigma'}{\langle P,\sigma\rangle
        \Downarrow_{\mathit{poly}}\sigma'}.
\label{eq:poly-semantics}
\end{equation}
As for
loops, $\rho_0$ is determined by the initial state $\sigma$.

\looseness=-1 For validation, each polyhedral instruction also carries affine read and write
summaries $\widehat R_I,\widehat W_I$, which map each point $\vec p$ to a
set of memory cells. The instruction interface computes them, for example by evaluating the
accesses of the instruction symbolically, and guarantees that every execution of the instance selected by $\vec p$
has $R\subseteq\widehat R_I(\vec p)$ and $W\subseteq\widehat W_I(\vec p)$.
The summaries thus
overapproximate the accesses of the instruction semantics.
An index $x=(I,\vec p)$ identifies a polyhedral instruction and one of its domain
points. Write $\theta_P(x)$ for its timestamp and
$\widehat R_x,\widehat W_x$ for its evaluated summaries.
For two such points $x,y$, write $x\bowtie y$ when their instruction
instances are permutable. The interface proves that Bernstein's
condition~\citep{bernstein1966analysis} implies permutability:
\begin{equation}
\left.
\begin{aligned}
 \widehat W_x\cap\widehat W_y&=\varnothing,\\
 \widehat W_x\cap\widehat R_y&=\varnothing,\\
 \widehat R_x\cap\widehat W_y&=\varnothing
\end{aligned}
\right\}
 \ \Longrightarrow\
 x\bowtie y.
\label{eq:bernstein}
\end{equation}
It excludes write--write, write--read, and read--write conflicts while
permitting shared reads. For the stencil,
\[
\begin{aligned}
 \widehat W_I(t,i)&=\{A[t,i]\},\\
 \widehat R_I(t,i)&=\{A[t-1,i+\delta]\mid\delta\in\{-1,0,1\}\}.
\end{aligned}
\]
Distinct updates at fixed $t$ write different cells and read the preceding
row, so they are permutable. The write at $(t-1,i+\delta)$ conflicts with
the read at $(t,i)$ when both updates belong to the domain.
Each polyhedral instruction thus has the form
$I=(\iota(\vec e),D_I,\theta_I,\widehat R_I,\widehat W_I)$. Write
$I\{D\mapsto D'\}$ for $I$ with domain $D'$, and likewise for the other
components.
We overload $\llbracket\cdot\rrbracket$ to write $\llbracket P\rrbracket$
for the polyhedral state relation.

\subsection{Polyhedral Compilation}
\label{sec:polyhedral-compilation}

Figure~\ref{fig:compiler-pipeline} follows compilation from source loop
$L_s$ to target loop $L_t$. Loop extraction $F_{\mathsf{ext}}$ constructs a
polyhedral program $P_{\mathsf{ext}}$. Index-set splitting $F_{\mathsf{iss}}$
splits the domain of an instruction into parts that can be scheduled
separately, giving $P_{\mathsf{split}}$, and affine scheduling
$F_{\mathsf{aff}}$ gives $P_{\mathsf{aff}}$. Tiling $F_{\mathsf{tile}}$ groups the scheduled instances
into $P_{\mathsf{tile}}$, and post-tiling affine scheduling
$F_{\mathsf{post}}$ can reorder the resulting tiles, giving
$P_{\mathsf{post}}$.
Parallelization $F_{\mathsf{par}}$ certifies a proposed schedule coordinate $d$
for parallel execution, and loop generation $F_{\mathsf{gen}}$ generates loops
from the program and the certified coordinate.

A component translates between program representations $\mathcal A$
and $\mathcal B$.
A transformation or a compiler pass
$F:\mathcal A\to\mathsf{Result}\langle\mathcal B\rangle$ returns a success value
$\mathsf{Ok}(b)$ or an error. A transformation validator
$V:\mathcal A\times\mathcal B\times\mathcal W\to\mathsf{bool}$ checks a
proposed output $b$ and witness $w$.
The witness type $\mathcal W$ contains the information needed by that check.
For example, for polyhedral programs $P$ and $Q$, the witness of
$V_{\mathsf{tile}}(P,Q,w)$ gives the schedule coordinates to tile and the tile
sizes.
Affine scheduling
supplies the complete proposal in $Q$, so its witness type is a singleton
and we write $V_{\mathsf{aff}}(P,Q)$.
The same validator checks affine schedules before and after tiling.
For parallelization, we abbreviate $V_{\mathsf{par}}(P,P,d)$ as
$V_{\mathsf{par}}(P,d)$: the source and target programs are both $P$, and
the witness $d$ specifies a proposed parallel coordinate.

\subsection{Correctness}
\label{sec:component-correctness}

Fix a program interface and write $\mathsf{Valid}(\sigma)$ for its
initial-state conditions, including $\mathsf{NA}_{\mathcal I}(\sigma)$.
For source and target state relations $\mathcal R_s,\mathcal R_t$
over this interface, define refinement by
\begin{equation}
\begin{aligned}
 \mathcal R_t\Refines\mathcal R_s
 \quad\Longleftrightarrow\quad
 \forall\sigma\,\sigma'.\;&\mathsf{Valid}(\sigma)\land
   \mathcal R_t(\sigma,\sigma')\Longrightarrow\\
 &\exists\sigma''.\
   \mathcal R_s(\sigma,\sigma'')\land\sigma'\ObsEq\sigma''.
\end{aligned}
\label{eq:refinement}
\end{equation}
Every terminating target execution from a valid initial state has a
source execution from the same state with an equivalent result. Loops
cannot diverge, since their bounds are finite for fixed parameters.
Writing $\llbracket\cdot\rrbracket$ for each representation's state
relation, component correctness takes the forms
\begin{equation}
\begin{aligned}
 F(a)=\mathsf{Ok}(b)&\ \Longrightarrow\
 \llbracket b\rrbracket\Refines\llbracket a\rrbracket,\\
 V(a,b,w)=\mathsf{true}&\ \Longrightarrow\
 \llbracket b\rrbracket\Refines\llbracket a\rrbracket.
\end{aligned}
\label{eq:stage-correctness}
\end{equation}
For a proposal $(b,w)$ returned by an untrusted optimizer $O(a)$,
the checked stage is
\begin{equation}
 F(a)=
 \begin{cases}
  \mathsf{Ok}(b),&\text{if }V(a,b,w)=\mathsf{true},\\
  \mathsf{Error},&\text{otherwise}.
 \end{cases}
\label{eq:validated-stage}
\end{equation}
Optimizer failure also returns an error, so a successful $F(a)$ implies
validator acceptance and hence the guarantee of
Equation~\eqref{eq:stage-correctness}. This gives the checked stages
$F_{\mathsf{iss}}$, $F_{\mathsf{aff}}$, $F_{\mathsf{tile}}$,
$F_{\mathsf{post}}$, and $F_{\mathsf{par}}$. The stage $F_{\mathsf{par}}$
passes $P$ and its certified parallel coordinate $d$ to loop generation, and
the guarantees compose into the compiler theorem of
Section~\ref{sec:end-to-end}.

For polyhedral programs $P,Q$, let $\mu$ be a bijection from the indices of $Q$ to those of $P$ that preserves their
instruction instances, and write $\widetilde x=\mu^{-1}(x)$ for the index of
$Q$ that corresponds to an index $x$ of $P$.
Write $x\prec_P y$ for $\theta_P(x)\prec\theta_P(y)$,
and define $\prec_Q$ likewise.
The order obligation concerns pairs that the source orders and the target
\mbox{ties or reverses}:
\begin{equation}
 x\prec_P y\ \land\ \neg(\widetilde x\prec_Q\widetilde y)
 \quad\Longrightarrow\quad
 x\bowtie y.
\label{eq:legal-reordering}
\end{equation}

\begin{proposition}[Instance Correspondence and Order]
\label{prop:correspondence-order}
Let $P,Q$ have the same parameter and initial-state conditions.
If, for every parameter valuation, a bijection $\mu$ preserves the
instruction instances and satisfies Equation~\eqref{eq:legal-reordering}
for all indices $x,y$ of $P$, then
$\llbracket Q\rrbracket\Refines\llbracket P\rrbracket$.
\end{proposition}

\looseness=-1 Proposition~\ref{prop:correspondence-order} states the permutation rule
of loop translation validation~\citep{zuck2005looptv} for polyhedral programs.
Its proof extends that of the affine validator~\citep{li2024affine}, where
$\mu$ is the identity. Given a list admitted by $Q$, the proof maps its points
through $\mu$ and stably sorts them by source timestamps, which yields a list
admitted by $P$. Equation~\eqref{eq:legal-reordering} makes every pair
swapped by the sort permutable, so the result is preserved.
The validators in Section~\ref{sec:tiling} use this
correspondence-and-order argument. Parallel generation in
Section~\ref{sec:target-completion} serializes parallel loops by the same
exchanges. Extraction in Section~\ref{sec:front-end} changes only the
representation: its schedules express the execution order of the source loop,
and its correctness follows by induction on the loop.

%% file: sections/source-to-midpoint.tex
Extraction $F_{\mathsf{ext}}$ computes the polyhedral program of a loop nest
$L_s$, with one polyhedral instruction for each instruction of $L_s$.
It is defined by recursion on the loop syntax. For a subprogram $L$,
$F_{\mathsf{ext}}(L,D,\alpha)$ takes the polyhedron $D$ of the enclosing bounds
and guards, over the parameters and the enclosing iterators, and the tuple
$\alpha$ of affine expressions that prefixes the timestamps of the instructions
in $L$. It returns the list of polyhedral instructions of $L$, and
$F_{\mathsf{ext}}(L_s)=F_{\mathsf{ext}}(L_s,\top,())$ for the unconstrained
polyhedron $\top$ and the empty tuple. Writing $\alpha\cdot e$ for $\alpha$
extended by an expression $e$, and reading a guard as the polyhedron of the
points that satisfy it, a successful extraction satisfies the following
equations, in which $\mathsf{Ok}$ is omitted:
\[
\begin{aligned}
 &F_{\mathsf{ext}}(\iota(\vec e),D,\alpha)=[(\iota(\vec e),D,\alpha)],\\
 &F_{\mathsf{ext}}(L_0;\ldots;L_{k-1},D,\alpha)=
   \mathop{+\!\!+}\nolimits_{r<k}F_{\mathsf{ext}}(L_r,D,\alpha\cdot r),\\
 &F_{\mathsf{ext}}(\mathsf{if}\ g\ \mathsf{then}\ L,D,\alpha)=
   F_{\mathsf{ext}}(L,D\cap g,\alpha),\\
 &F_{\mathsf{ext}}(\mathsf{for}\ i\in[e_\ell,e_u)\ \mathsf{do}\ L,D,\alpha)\\
 &\qquad=F_{\mathsf{ext}}(L,D\cap\{e_\ell\leq i<e_u\},\alpha\cdot i).
\end{aligned}
\]
\looseness=-1 An instruction yields the polyhedral instruction $I$ with $D_I=D$,
$\theta_I(\vec p)=\llbracket\alpha\rrbracket_\rho$ for the environment $\rho$
of $\vec p$, and the summaries $\widehat R_I,\widehat W_I$ that the instruction
interface computes for $\iota(\vec e)$.
For Program~\ref{prog:running-source}, the two loops extend $\alpha$ to
$(t,i)$ and $D$ to the bounds $1\leq t<T$, $1\leq i<N-1$, so
$F_{\mathsf{ext}}$ returns the instruction $I$ of
Section~\ref{sec:polyhedral-programs}, with $\theta_I(t,i)=(t,i)$, the original
order of Figure~\ref{fig:stencil-transformations}(a).
Extraction checks that the loop nest lies in the source fragment of
Section~\ref{sec:loop-programs} and that every access is affine, and fails
otherwise.

\begin{lemma}[Extraction Preserves Instruction Lists]
\label{lem:extraction-decomposition}
Suppose $F_{\mathsf{ext}}(L_s)=\mathsf{Ok}(P_{\mathsf{ext}})$. Then, for
all $\rho_0$ and $\pi$,
\[
 \mathsf{Order}_{\rho_0}(P_{\mathsf{ext}},\pi)
 \quad\Longrightarrow\quad
 \langle L_s,\rho_0\rangle\Downarrow_{\mathit{tr}}\pi.
\]
\end{lemma}

\begin{proof}[Proof sketch]
In $P_{\mathsf{ext}}$, the timestamp of an instance records its path
through $L_s$: the position within each enclosing sequence and the value of
each enclosing iterator. The judgment $\langle L_s,\rho_0\rangle\Downarrow_{\mathit{tr}}\pi$
lists instances in the lexicographic order of these paths, since sequencing
concatenates the lists of the children in order and a sequential loop
concatenates its iterations in increasing order
(Equation~\eqref{eq:loop-sequences}). The bounds and guards select the same
instances in both programs, so every list $\pi$ with
$\mathsf{Order}_{\rho_0}(P_{\mathsf{ext}},\pi)$ is admitted by $L_s$ under
$\rho_0$. The
mechanized proof carries out this argument by structural induction, treating
the iterators that enclose a subprogram as parameters.
\end{proof}

\looseness=-1 Both semantics take $\rho_0$ from the initial state and
execute $\pi$ through the same instruction interface, so
Lemma~\ref{lem:extraction-decomposition} gives
\[
 F_{\mathsf{ext}}(L_s)=\mathsf{Ok}(P_{\mathsf{ext}})
 \ \Longrightarrow\
 \llbracket P_{\mathsf{ext}}\rrbracket\Refines\llbracket L_s\rrbracket.
\]

%% file: sections/tiling.tex
\looseness=-1 On
extracted polyhedral programs, \PolCert{} performs the main transformations of
classic polyhedral optimizers~\citep{bondhugula2008pluto}, namely index-set
splitting, affine scheduling, tiling, and parallelization, each checked by a
verified validator.
Each validator aligns the optimized program with the source program instance
by instance, in a way specific to the transformation, and checks that the
alignment is one to one and preserves every dependence, which are precisely
the premises of Proposition~\ref{prop:correspondence-order}.

\subsection{Index-Set Splitting}

Index-set splitting partitions the domain of a polyhedral instruction
and replaces the instruction by one copy per part, so that subsequent scheduling
can treat the parts separately~\citep{griebl1999oniss}. In the loop
$\mathsf{for}\ i\in[0,N)\ \mathsf{do}\ A[i]\gets A[N-1-i]$, the motivating
example of~\citep{griebl1999oniss}, every dependence
crosses the midpoint, so splitting at $2i\leq N-1$ yields two copies whose
iterations are independent ($N=6$):
\begin{center}
\begin{tikzpicture}[x=0.72cm,y=0.5cm,>={Stealth[length=3.2pt]},font=\scriptsize]
 \foreach \i in {0,...,5}
   \node[circle,fill,inner sep=1.1pt,label={[inner sep=1pt]below:$\i$}] (p\i) at (\i,0) {};
 \foreach \a/\b/\h in {0/5/50,1/4/55,2/3/75}
   \draw[->,shorten <=1.5pt,shorten >=1.5pt] (p\a) to[bend left=\h] (p\b);
 \draw[dashed] (2.5,-1.05) -- (2.5,2.1);
 \node[anchor=east] at (2.35,-1.15) {$2i\leq N-1$};
 \node[anchor=west] at (2.65,-1.15) {$2i>N-1$};
\end{tikzpicture}
\end{center}

A split is described by cuts, each an affine inequality read as the set of
points that satisfy it. For a sign $s\in\{-,+\}$, $H^{s}$ denotes a cut $H$ if
$s={+}$ and its complement over integer points if $s={-}$. Following
\citet{griebl1999oniss}, cuts $H_1,\ldots,H_k$ split a domain $D$ into $2^k$
parts, one for each choice between a cut and its complement, so that a sign
vector $\vec s=(s_1,\ldots,s_k)\in\{-,+\}^k$ names the part
$D\cap\bigcap_h H_h^{s_h}$. Since every cut can double the number of copies,
compilers keep $k$ small to control code
growth~\citep{barton2005generalizediss}.

To validate a split, $V_{\mathsf{iss}}(P,Q,w)$ must align
$Q=[J_1,\ldots,J_n]$ with $P$: each copy $J_j$ copies an instruction $I\in P$
and covers one part of $D_I$. The witness records this alignment $\alpha$. It
lists the cuts and, for each $J_j$, the pair $\alpha(j)=(I,\vec s)$ of the source
instruction $I$ and the sign vector $\vec s$ of the part that $J_j$ covers:
\[
 w=\bigl([H_1,\ldots,H_k],\ [\alpha(1),\ldots,\alpha(n)]\bigr).
\]
In the example, $w=([\{2i\leq N-1\}],[(I,+),(I,-)])$ aligns both copies
with $I$, the first on the side $2i\leq N-1$ and the second on the other side.
The validator is
\[
\begin{aligned}
 V_{\mathsf{iss}}(P,Q,w)={}&\mathsf{bij}(\alpha)\\
 &\land\ \forall j.\
   J_j=I\{D\mapsto D_I\cap\textstyle\bigcap_{h}H_h^{s_h}\},
\end{aligned}
\]
\looseness=-1 where $(I,\vec s)=\alpha(j)$, and $\mathsf{bij}(\alpha)$ states that $\alpha$ is a bijection from the
copies onto $P\times\{-,+\}^k$. The first conjunct makes the copies of each $I$
partition $D_I$, and the second keeps all other components.

The two conjuncts make the map from each point of a copy to the same point of its source a bijection that
preserves instruction instances and timestamps, so no pair changes order, and
Proposition~\ref{prop:correspondence-order} yields
\[
 V_{\mathsf{iss}}(P,Q,w)=\mathsf{true}
 \ \Longrightarrow\
 \llbracket Q\rrbracket\Refines\llbracket P\rrbracket.
\]

\subsection{Affine Scheduling}
\label{sec:affine-validator}

\looseness=-1 Affine scheduling replaces the schedule $\theta_I$ of every polyhedral
instruction by a new affine schedule, which reorders the instances to expose
locality or parallelism~\citep{bondhugula2008pluto}. The proposal
$Q=[J_1,\ldots,J_m]$ thus differs from $P=[I_1,\ldots,I_m]$ only in its
schedules. The alignment is the identity, so the existing validator
$V_{\mathsf{aff}}(P,Q)$~\citep{li2024affine} only checks dependences, which
takes no witness.

Access conflicts fall into the classes write--write, write--read, and
read--write, written $\tau\in\{\mathsf{WW},\mathsf{WR},\mathsf{RW}\}$. For
indices $x,y$ of $P$ at the same parameter values, $\mathsf{Conflict}^{\mathsf{WR}}(x,y)$
states $\widehat W_x\cap\widehat R_y\neq\varnothing$, and similarly for
$\mathsf{WW}$ and $\mathsf{RW}$. Since the alignment is the identity,
$\widetilde x=x$ and $\widetilde y=y$, and the validator forms
\[
\begin{aligned}
 E^\tau_{I,J}=\{(x,y)\mid{}&x=(I,\vec p),\ y=(J,\vec p'),\\
 &x\prec_P y,\ \neg(x\prec_Q y),\ \mathsf{Conflict}^{\tau}(x,y)\}.
\end{aligned}
\]
These sets contain the conflicting pairs whose order $Q$ ties or reverses.
The validator is
\[
\begin{aligned}
 &V_{\mathsf{aff}}(P,Q)=\bigl(\forall j.\ J_j=I_j\{\theta\mapsto\theta_{J_j}\}\bigr)\\
 &\quad\land\bigl(\forall I,J\in P,\ \tau\in\{\mathsf{WW},\mathsf{WR},\mathsf{RW}\}.\
   E^\tau_{I,J}=\varnothing\bigr).
\end{aligned}
\]
Lexicographic comparisons expand each $E^\tau_{I,J}$ into finite unions of
affine conjunctions, and the Verified Polyhedron Library
VPL~\citep{boulme2018vpl} proves each conjunction empty.

The identity alignment preserves instruction instances, and since every
$E^\tau_{I,J}$ is empty, no pair that $Q$ ties or reverses conflicts.
Bernstein's condition makes these pairs permutable, and
Proposition~\ref{prop:correspondence-order} yields
\[
 V_{\mathsf{aff}}(P,Q)=\mathsf{true}
 \ \Longrightarrow\
 \llbracket Q\rrbracket\Refines\llbracket P\rrbracket.
\]

\input{figures/stencil-transformations}

\paragraph{Skewing the stencil.}
Figure~\ref{fig:stencil-transformations}(a) shows the updates of
Program~\ref{prog:running-source} and their dependences. The skew
$\theta_{\mathsf{aff}}(t,i)=(t,t+i)$ shifts each row $t$ by $t$, giving the
coordinates $(t,j)$ with $j=t+i$. It keeps the execution order, since $t+i$
increases with $i$ at fixed $t$, so no pair is tied or reversed and
$V_{\mathsf{aff}}$ accepts it. Its purpose is the coordinate $j$, along which
Section~\ref{sec:tiling-validator} tiles the loop, as
Figure~\ref{fig:stencil-transformations}(b) shows.

\subsection{Tiling}
\label{sec:tiling-validator}

Tiling groups instruction instances into tiles of fixed sizes and executes
the tiles one after another~\citep{irigoin1988supernode}. It applies to a
\emph{band}, consecutive schedule coordinates that become consecutive nested
loops in the generated code. It divides each band coordinate by its tile size,
rounding down, and schedules the quotients, the \emph{tile coordinates},
before the band. In the skewed stencil, the band is $(t,j)$. For positive tile
sizes $B_t,B_s$, the tile coordinates are $q=\lfloor t/B_t\rfloor$ and
$r=\lfloor j/B_s\rfloor$, and the tiled schedule
$\theta_{\mathsf{tile}}(q,r,t,i)=(q,r,t,t+i)$ orders tiles by $(q,r)$, then
updates within each tile by $(t,j)$. In
Figure~\ref{fig:stencil-transformations}(b), the shaded tile contains updates
\figrank{6} to \figrank{9}, so updates \figrank{8} and \figrank{9} reuse values
just written by updates \figrank{6} and~\figrank{7}. Each point $(q,r,t,i)$
still contributes the instance $\iota(t,i)$.

To validate tiling, $V_{\mathsf{tile}}(P,Q,w)$ must align
$Q=[J_1,\ldots,J_m]$ with $P=[I_1,\ldots,I_m]$: each $J_j$ extends the points
of $I_j$ with tile coordinates $\vec q=(q_0,\ldots,q_{k-1})$, and each point
$(\vec q,\vec p)$ of $J_j$ contributes the instance of $\vec p$ in $I_j$. The
witness determines $\vec q$ from $\vec p$. For each polyhedral instruction, it
lists pairs $(e_h,B_h)$ of an affine expression and a positive size, which
define the tile coordinates $q_h=\lfloor e_h(\vec p)/B_h\rfloor$ for $h<k$.
For the stencil, the pairs are $(t,B_t)$ and $(t+i,B_s)$.

The validator requires every $\theta_I$ to have $e_0,\ldots,e_{k-1}$ at
$k$ consecutive coordinates, the same for all polyhedral instructions, and the
sizes to agree. These coordinates form the band. For an index $x=(I,\vec p)$
of $P$, they split its timestamp into a prefix, the band
$b(x)=(b_0(x),\ldots,b_{k-1}(x))$ with $b_h(x)=e_h(\vec p)$, and a suffix:
\[
 \theta_P(x)=a(x)\cdot b(x)\cdot c(x),
\]
where $\cdot$ concatenates tuples. For the stencil, $b(x)=(t,j)$, and
$a(x)$ and $c(x)$ are empty. The witness thus fixes the domain and the
schedule of each $J_j$: it adds $\vec q$ to the domain and inserts $\vec q$ before the
band in the schedule. The alignment $\mu$ drops $\vec q$:
\begin{equation}
\begin{aligned}
 J_j&=I_j\{D\mapsto D'_{I_j},\ \theta\mapsto\theta'_{I_j}\},\\
 \mu(J_j,\vec q,\vec p)&=(I_j,\vec p),\\
 D'_I&=\{(\vec q,\vec p)\mid\vec p\in D_I,\\
 &\qquad\forall h<k.\ B_hq_h\leq b_h(x)<B_h(q_h+1)\},\\
 \theta'_I(\vec q,\vec p)&=a(x)\cdot\vec q\cdot b(x)\cdot c(x).
\end{aligned}
\label{eq:tiling-witness}
\end{equation}
$J_j$ keeps the instruction and the access summaries of $I_j$, which do
not mention $\vec q$, so $\mu$ preserves instruction instances. For the stencil,
$\vec q=(q,r)$, and $\theta'_I$ is $\theta_{\mathsf{tile}}$.

\begin{samepage}
\begin{proposition}[Tiling Correspondence]
\label{thm:exact-realization}
If $Q$ satisfies~\eqref{eq:tiling-witness}, then, for every
parameter valuation, $\mu$ is a bijection from the
indices of $Q$ to those of $P$ that preserves instruction instances.
\end{proposition}
\end{samepage}

Since the bounds force $q_h=\lfloor b_h(x)/B_h\rfloor$, each index $x$ of
$P$ has exactly one preimage under~$\mu$.

\paragraph{The permutable band.}
Grouping
updates into tiles can reverse their order. The updates at $(2,4)$ and
$(3,1)$, numbered \figrank{10} and \figrank{8} in Figure~\ref{fig:stencil-transformations}(b),
have source timestamps $(2,6)\prec(3,4)$ and tiled timestamps
$(1,3,2,6)\succ(1,2,3,4)$. The reversal is legal because the two updates have
no conflicting accesses. Polyhedral optimizers therefore tile only a
\emph{permutable band}~\citep{bondhugula2008pluto}, along which no dependence
decreases any band coordinate. The validator establishes the semantic form of
this condition, for every parameter valuation and indices $x,y$ of $P$:
\begin{equation}
\begin{aligned}
 &x\prec_P y\ \land\ a(x)=a(y)\ \land\
 \bigl(\exists h<k.\ b_h(x)>b_h(y)\bigr)\\
 &\hspace{6em}\Longrightarrow\quad x\bowtie y.
\end{aligned}
\label{eq:band-condition}
\end{equation}
Equivalently, a source-ordered pair that agrees on $a$ and is not
permutable is nondecreasing in every band coordinate.

To establish Equation~\eqref{eq:band-condition}, the validator forms, for
each band coordinate $h$, the sets of Section~\ref{sec:affine-validator} with
the premise of Equation~\eqref{eq:band-condition} as the order condition:
\[
\begin{aligned}
 E^\tau_{I,J,h}=\{(x,y)\mid{}&x=(I,\vec p),\ y=(J,\vec p'),\\
 &x\prec_P y,\ a(x)=a(y),\ b_h(x)>b_h(y),\\
 &\mathsf{Conflict}^{\tau}(x,y)\}.
\end{aligned}
\]
The validator is
\[
\begin{aligned}
 &V_{\mathsf{tile}}(P,Q,w)=\bigl(\forall j.\
   J_j=I_j\{D\mapsto D'_{I_j},\theta\mapsto\theta'_{I_j}\}\bigr)\\
 &\quad\land\bigl(\forall I,J\in P,\ \tau\in\{\mathsf{WW},\mathsf{WR},\mathsf{RW}\},\ h<k.\
   E^\tau_{I,J,h}=\varnothing\bigr).
\end{aligned}
\]
VPL proves each $E^\tau_{I,J,h}$ empty as in
Section~\ref{sec:affine-validator}, and Bernstein's condition then gives
Equation~\eqref{eq:band-condition}.

\begin{lemma}[Tiling Reversals]
\label{lem:tiling-reversals}
Let $Q$ satisfy Equation~\eqref{eq:tiling-witness}.
For indices $x,y$ of $P$ with counterparts $\widetilde x,\widetilde y$ in
$Q$,
\[
\begin{aligned}
 &x\prec_P y\ \land\neg(\widetilde x\prec_Q\widetilde y)\\
 &\quad\Longrightarrow\quad
 a(x)=a(y)\ \land\ \exists h<k.\ b_h(x)>b_h(y).
\end{aligned}
\]
\end{lemma}

Suppose $x\prec_P y$. Since every $\theta'_I$ keeps $a$ in front,
$a(x)\prec a(y)$ gives $\widetilde x\prec_Q\widetilde y$. If $a(x)=a(y)$ and
every $b_h(x)\leq b_h(y)$, monotonicity of division by $B_h>0$ makes every
tile coordinate of $\widetilde x$ at most that of $\widetilde y$.
Either the tile coordinates order $\widetilde x$ before $\widetilde y$, or
they are equal and $b\cdot c$ orders the pair as in $P$. In both cases
$\widetilde x\prec_Q\widetilde y$, and contraposition gives the lemma.

Proposition~\ref{thm:exact-realization}
makes $\mu$ a bijection that preserves instruction instances.
Lemma~\ref{lem:tiling-reversals} and Equation~\eqref{eq:band-condition} make
every pair that $Q$ ties or reverses permutable, and
Proposition~\ref{prop:correspondence-order} yields
\[
 V_{\mathsf{tile}}(P,Q,w)=\mathsf{true}
 \ \Longrightarrow\
 \llbracket Q\rrbracket\Refines\llbracket P\rrbracket.
\]

\paragraph{Two-level tiling.}
Two-level tiling~\citep{renganarayana2007multilevel} introduces fine and
coarse tile coordinates $f_h=\lfloor b_h(x)/B_h\rfloor$ and
$g_h=\lfloor f_h/C_h\rfloor$, with positive sizes $B_h,C_h$ shared by all
polyhedral instructions. In the witness, each fine pair is followed by a
coarse pair $(f_h,C_h)$, whose expression is a fine tile coordinate. Both are
added to every domain, and every schedule replaces $\vec q$ by the grouped layout $\vec g\cdot\vec f$ or by the interleaved layout
$(f_0,g_0,\ldots,f_{k-1},g_{k-1})$.
Each index of $P$ determines $\vec f$, which determines $\vec g$, so $\mu$ is
again a bijection. Both $f_h$ and $g_h$ are monotone in $b_h(x)$, so
Lemma~\ref{lem:tiling-reversals} extends to both layouts, and
$V_{\mathsf{tile}}$ checks the same sets $E^\tau_{I,J,h}$.

\paragraph{Diamond tiling.}
Diamond tiling~\citep{bondhugula2017diamond} schedules a stencil so that
tiling its band yields tiles that start concurrently along the first time
step. For Program~\ref{prog:running-source}, the band is $(t+i,t-i)$, and its
rectangular tiles are diamonds in the $(t,i)$ plane. Diamond tiling can thus be
decomposed into an affine schedule that produces the band and ordinary tiling
of that band. $V_{\mathsf{aff}}$ validates the schedule and $V_{\mathsf{tile}}$
the tiling, so diamond tiling needs no validator of its own.

\subsection{Parallelization}
\label{sec:parallel-validator}

Polyhedral optimizers transform programs to expose concurrency and propose loops to execute in parallel~\citep{bondhugula2008pluto}. In the polyhedral model,
such a proposal selects a schedule coordinate $d$, which
serves as the witness, and leaves the program unchanged.
Parallel execution interleaves instruction instances from different iterations,
so the validator checks that these iterations have no conflicting accesses.

Parallel execution of the loop that scans coordinate $d$ may reorder any
two indices $x,y$ from distinct iterations: their timestamps agree on the
prefix $\theta_P(x)_{<d}$ before $d$ and differ in the coordinate
$\theta_P(x)_d$, with coordinates numbered from zero. Since equal timestamps permit either order
(Section~\ref{sec:polyhedral-programs}), $V_{\mathsf{par}}$ reduces the check
to affine validation of a schedule that ties these pairs. Let $P_{\leq d}$ and
$P_{<d}$ truncate every schedule of $P$ to the prefix $\theta_P(x)_{\leq d}$
through $d$ and to $\theta_P(x)_{<d}$, respectively. For $d$ below the
timestamp dimension,
\[
 V_{\mathsf{par}}(P,d)=V_{\mathsf{aff}}(P_{\leq d},P_{<d}),
\]
and $V_{\mathsf{par}}(P,d)$ is false otherwise.

Truncation never reverses a pair, and the pairs that $P_{<d}$ ties but
$P_{\leq d}$ orders are exactly those from distinct iterations. The sets
$E^\tau_{I,J}$ of $V_{\mathsf{aff}}(P_{\leq d},P_{<d})$ thus consist of the
conflicting pairs from distinct iterations, and their emptiness and Bernstein's
condition give, for every parameter valuation and indices $x,y$ of $P$,
\begin{equation}
\begin{aligned}
 &V_{\mathsf{par}}(P,d)=\mathsf{true}\\
 &\quad\land\ \theta_P(x)_{<d}=\theta_P(y)_{<d}\\
 &\quad\land\ \theta_P(x)_d\ne\theta_P(y)_d
 \quad\Longrightarrow\quad x\bowtie y.
\end{aligned}
\label{eq:parallel-eligibility}
\end{equation}
Section~\ref{sec:target-completion} uses it to run the loops that scan $d$
in parallel.

\paragraph{Parallelizing the tiled stencil.}
The tiled stencil of Figure~\ref{fig:stencil-transformations}(b) can run
in parallel along the anti-diagonals of its tiles, which are called wavefronts~\citep{lamport1974parallel,wolfe1986skewing}.
The post-tiling schedule $\theta_{\mathsf{post}}(q,r,t,i)=(q+r,r,t,i)$ executes
the wavefronts $\omega=q+r$ in order
(Figure~\ref{fig:stencil-transformations}(c)). Every dependence between tiles
goes up or to the right in the figure, so the tiles of one wavefront are
independent and can execute concurrently, as the shaded pairs at $\omega=2$ and
$\omega=4$ illustrate. $V_{\mathsf{aff}}$ validates $\theta_{\mathsf{post}}$.
For $d=1$, $P_{\leq 1}$ and $P_{<1}$ keep $(\omega,r)$ and $\omega$, so
$V_{\mathsf{par}}$ checks exactly the pairs from distinct tiles of one
wavefront, finds no conflict, and certifies $r$.

%% file: figures/stencil-transformations.tex
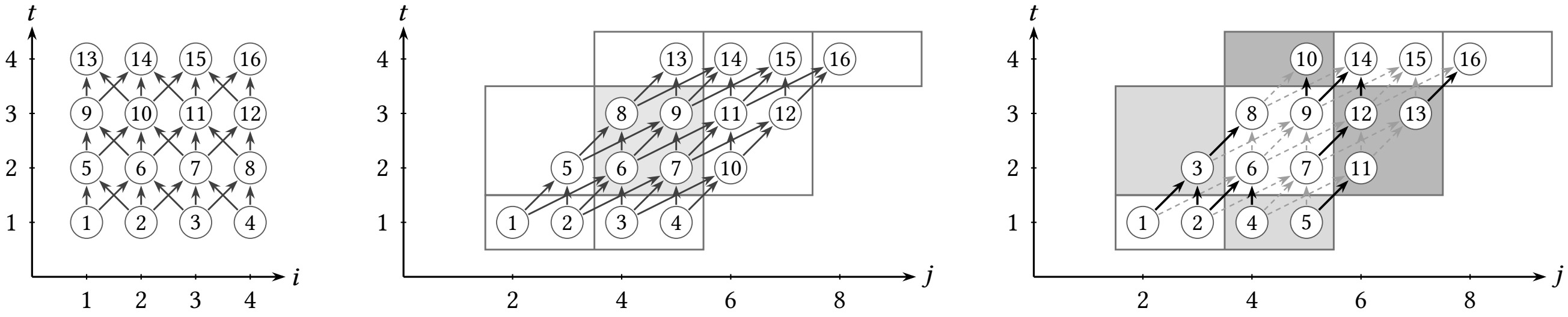
\begin{figure*}[t]
\centering
\begingroup
\tikzset{
  sf axis/.style={-{Stealth[length=1.5mm,width=1mm]},line width=0.6pt},
  sf dep/.style={-{Stealth[length=1.45mm,width=1mm]},black!75,
    line width=0.55pt,shorten <=5.5pt,shorten >=5.5pt},
  sf faint dep/.style={sf dep,black!38,line width=0.45pt,
    dash pattern=on 1.6pt off 1.3pt},
  sf key dep/.style={sf dep,black,line width=0.7pt},
  sf tile/.style={black!55,line width=0.55pt},
  sf point/.style={circle,draw=black!65,fill=white,line width=0.35pt,
    minimum size=10pt,inner sep=0pt,font=\fontsize{7.5}{9}\selectfont},
  every node/.style={font=\fontsize{8.5}{10}\selectfont,inner sep=1.5pt}
}
\begin{subfigure}[t]{0.22\textwidth}
\centering
\begin{adjustbox}{max width=\linewidth}
\begin{tikzpicture}[x=0.60cm,y=0.60cm]
  \path[use as bounding box] (-0.6,-0.65) rectangle (5.15,5.05);
  \draw[sf axis] (0,0) -- (4.65,0) node[right] {$i$};
  \draw[sf axis] (0,0) -- (0,4.6) node[above] {$t$};
  \foreach \i in {1,...,4}{
    \draw (\i,0.05) -- (\i,-0.05) node[below=2pt] {$\i$};
  }
  \foreach \t in {1,...,4}{
    \draw (0.05,\t) -- (-0.05,\t) node[left=2pt] {$\t$};
  }
  \foreach \t in {2,...,4}{
    \foreach \i in {1,...,4}{
      \foreach \delta in {-1,0,1}{
        \pgfmathtruncatemacro{\src}{\i+\delta}
        \ifnum\src>0\ifnum\src<5
          \draw[sf dep] (\src,{\t-1}) -- (\i,\t);
        \fi\fi
      }
    }
  }
  \foreach \t in {1,...,4}{
    \foreach \i in {1,...,4}{
      \pgfmathtruncatemacro{\rank}{4*(\t-1)+\i}
      \node[sf point] at (\i,\t) {\rank};
    }
  }
\end{tikzpicture}
\end{adjustbox}
\caption{Original order $(t,i)$.}
\end{subfigure}\hfill
\begin{subfigure}[t]{0.38\textwidth}
\centering
\begin{adjustbox}{max width=\linewidth}
\begin{tikzpicture}[x=0.60cm,y=0.60cm]
  \path[use as bounding box] (-0.6,-0.65) rectangle (9.9,5.05);
  \fill[black!10] (3.5,1.5) rectangle (5.5,3.5);
  \draw[sf tile] (1.5,0.5) rectangle (5.5,1.5);
  \draw[sf tile] (1.5,1.5) rectangle (7.5,3.5);
  \draw[sf tile] (3.5,3.5) rectangle (9.5,4.5);
  \draw[sf tile] (3.5,0.5) -- (3.5,3.5);
  \draw[sf tile] (5.5,1.5) -- (5.5,4.5);
  \draw[sf tile] (7.5,3.5) -- (7.5,4.5);
  \draw[sf axis] (0,0) -- (9.4,0) node[right] {$j$};
  \draw[sf axis] (0,0) -- (0,4.6) node[above] {$t$};
  \foreach \j in {2,4,6,8}{
    \draw (\j,0.05) -- (\j,-0.05) node[below=2pt] {$\j$};
  }
  \foreach \t in {1,...,4}{
    \draw (0.05,\t) -- (-0.05,\t) node[left=2pt] {$\t$};
  }
  \foreach \t in {2,...,4}{
    \foreach \i in {1,...,4}{
      \foreach \delta in {-1,0,1}{
        \pgfmathtruncatemacro{\src}{\i+\delta}
        \ifnum\src>0\ifnum\src<5
          \draw[sf dep] ({\t-1+\src},{\t-1}) -- ({\t+\i},\t);
        \fi\fi
      }
    }
  }
  \foreach \t/\j/\rank in {1/2/1,1/3/2,1/4/3,1/5/4,
      2/3/5,2/4/6,2/5/7,2/6/10,3/4/8,3/5/9,3/6/11,3/7/12,
      4/5/13,4/6/14,4/7/15,4/8/16}{
    \node[sf point] at (\j,\t) {\rank};
  }
\end{tikzpicture}
\end{adjustbox}
\caption{Skewed by $j=t+i$ and tiled.}
\end{subfigure}\hfill
\begin{subfigure}[t]{0.38\textwidth}
\centering
\begin{adjustbox}{max width=\linewidth}
\begin{tikzpicture}[x=0.60cm,y=0.60cm]
  \path[use as bounding box] (-0.6,-0.65) rectangle (9.9,5.05);
  \fill[black!14] (1.5,1.5) rectangle (3.5,3.5);
  \fill[black!14] (3.5,0.5) rectangle (5.5,1.5);
  \fill[black!28] (3.5,3.5) rectangle (5.5,4.5);
  \fill[black!28] (5.5,1.5) rectangle (7.5,3.5);
  \draw[sf tile] (1.5,0.5) rectangle (5.5,1.5);
  \draw[sf tile] (1.5,1.5) rectangle (7.5,3.5);
  \draw[sf tile] (3.5,3.5) rectangle (9.5,4.5);
  \draw[sf tile] (3.5,0.5) -- (3.5,3.5);
  \draw[sf tile] (5.5,1.5) -- (5.5,4.5);
  \draw[sf tile] (7.5,3.5) -- (7.5,4.5);
  \draw[sf axis] (0,0) -- (9.4,0) node[right] {$j$};
  \draw[sf axis] (0,0) -- (0,4.6) node[above] {$t$};
  \foreach \j in {2,4,6,8}{
    \draw (\j,0.05) -- (\j,-0.05) node[below=2pt] {$\j$};
  }
  \foreach \t in {1,...,4}{
    \draw (0.05,\t) -- (-0.05,\t) node[left=2pt] {$\t$};
  }
  \foreach \t/\j/\rank in {1/2/1,1/3/2,1/4/4,1/5/5,
      2/3/3,2/4/6,2/5/7,2/6/11,3/4/8,3/5/9,3/6/12,3/7/13,
      4/5/10,4/6/14,4/7/15,4/8/16}{
    \node[sf point] (sf-c-\rank) at (\j,\t) {\rank};
  }
  \foreach \src/\dst in {1/6,2/7,3/9,4/7,4/11,5/7,
      6/8,6/9,6/12,7/9,7/13,11/12,11/13,
      8/10,8/14,9/15,12/15,13/15,12/16}{
    \draw[sf faint dep] (sf-c-\src.center) -- (sf-c-\dst.center);
  }
  \foreach \src/\dst in {1/3,2/3,2/6,4/6,5/11,3/8,7/12,
      9/10,9/14,12/14,13/16}{
    \draw[sf key dep] (sf-c-\src.center) -- (sf-c-\dst.center);
  }
\end{tikzpicture}
\end{adjustbox}
\caption{Wavefronts of parallel tiles.}
\end{subfigure}
\endgroup
\caption{Transformations of Program~\ref{prog:running-source}, with parameters
$T=5$, $N=6$, and tile sizes $B_t=B_s=2$.
All panels show the same sixteen updates and dependences. Numbers give execution ranks, which in (c) form an order of the parallel loops.
In (c), selected tile dependences are solid, others dashed.
Shaded pairs run concurrently:
$\omega=2$ in light gray, $\omega=4$ in dark gray.}
\Description{Three coordinate plots in one row, with equal axis units.
All show sixteen numbered stencil updates. Panel (a) uses i,t coordinates;
panels (b) and (c) both use j=t+i,t and identical tile outlines.
All panels show all thirty dependences between updates.
The third highlights eleven dependences with dark solid arrows:
1 to 3, 2 to 3, 2 to 6, 4 to 6, 5 to 11, 3 to 8, 7 to 12,
9 to 10, 9 to 14, 12 to 14, and 13 to 16.
These cover all ten pairs of dependent tiles. The remaining nineteen
dependences use light gray dashed arrows. The light gray pair has
q=0,r=2 and q=1,r=1, with q+r=2. The dark gray pair has
q=2,r=2 and q=1,r=3, with q+r=4, containing update 10 and updates
11,12,13 respectively. Tiles within each pair have no dependence between
them and can execute concurrently.
Numbers in the third panel give one order admitted by the generated
parallel loops.}
\label{fig:stencil-transformations}
\end{figure*}

%% file: sections/target-completion.tex
Loop generation $F_{\mathsf{gen}}$ translates a polyhedral program into a
loop program. It reuses the verified generator of \citet{courant2021verified}
and extends it with the parallel loops of Section~\ref{sec:loop-programs}.
This section omits some verified post-passes that clean up the generated
code.

\looseness=-1 This generator turns each schedule coordinate into one level of the generated code: a loop when the coordinate
ranges over several values, and a sequential composition when constant values
order the statements. It scans the coordinates in order. At each level, it
projects the scheduled domains to select the statements of the level
and to derive their bounds and guards, then recurses into their bodies.

Its correctness follows from an invariant of this recursion: when the
enclosing levels fix the timestamp prefix $\gamma$, the body that the next
level executes for value $v$ contains exactly the instances whose timestamps
start with $\gamma\cdot v$, in timestamp order. Induction on the levels shows
that the generated loops execute every instruction instance exactly once and
in timestamp order. Without a certified coordinate, $F_{\mathsf{gen}}$ is this
generator and inherits its theorem:
\[
 F_{\mathsf{gen}}(P)=\mathsf{Ok}(L_{\mathsf{seq}})
 \ \Longrightarrow\
 \llbracket L_{\mathsf{seq}}\rrbracket\Refines\llbracket P\rrbracket.
\]

We extend the generator with parallel loops. Given the coordinate $d$
certified by $V_{\mathsf{par}}$, $F_{\mathsf{gen}}((P,d))$ gives mode
$\mathsf{par}$ to the loops of the level that scans $d$ and otherwise proceeds
as the sequential generator, so its output $L_{\mathsf{par}}$ differs from the
output $L_{\mathsf{seq}}$ of $F_{\mathsf{gen}}(P)$ only in these modes. The
invariant identifies what the iterations of a parallel loop execute: within
one execution of a loop at the level of $d$, instances of distinct iterations
come from indices that agree before $d$ and differ at $d$.
Equation~\eqref{eq:parallel-eligibility} makes these instances permutable, so
adjacent exchanges turn every list admitted by $L_{\mathsf{par}}$ into the list
admitted by $L_{\mathsf{seq}}$ with an equivalent final state, and
$\llbracket L_{\mathsf{par}}\rrbracket\Refines\llbracket
L_{\mathsf{seq}}\rrbracket$. With the sequential theorem, this yields
\[
\begin{gathered}
 V_{\mathsf{par}}(P,d)=\mathsf{true}
 \ \land\ F_{\mathsf{gen}}((P,d))=\mathsf{Ok}(L_{\mathsf{par}})\\
 \Longrightarrow\quad
 \llbracket L_{\mathsf{par}}\rrbracket\Refines\llbracket P\rrbracket.
\end{gathered}
\]

\paragraph{The parallelized stencil.}
\looseness=-1 Program~\ref{prog:running-target} shows, in simplified form, the loops
generated for the parallelized tiled stencil of
Figure~\ref{fig:stencil-transformations}(c), with positive tile sizes
$B_t,B_s$. The outer loop scans the wavefronts
$\omega$, the parallel loop scans the tiles $r$ of one wavefront, and the inner
$t,i$ loops enumerate the updates of tile $(\omega-r,r)$. At fixed $\omega$,
the iterations of $r$ execute the instances with prefixes $(\omega,r)$, so the
tiles of a wavefront may run in any order.

\begin{lstlisting}[style=polcertprogram,float=tbp,
  caption={Program~\ref{prog:running-source} after tiling and parallelization.},
  label={prog:running-target}]
for $\omega\in[0,\lceil T/B_t\rceil+\lceil(T+N-2)/B_s\rceil-1)$ do
  for$^{\mathsf{par}}$ $r\in[\max(0,\omega-\lceil T/B_t\rceil+1),$
            $\min(\lceil(T+N-2)/B_s\rceil,\omega+1))$ do
    for $t\in[\max(1,(\omega-r)B_t),\min(T,(\omega-r+1)B_t))$ do
      for $i\in[\max(1,rB_s-t),\min(N-1,(r+1)B_s-t))$ do
        $A[t,i]\gets A[t-1,i-1]+A[t-1,i]+A[t-1,i+1]$
\end{lstlisting}

\FloatBarrier

%% file: sections/end-to-end.tex
The guarantees of Sections~\ref{sec:front-end}--\ref{sec:target-completion}
compose by transitivity into end-to-end correctness. The compiler of
Figure~\ref{fig:compiler-pipeline} runs its stages in sequence and fails as
soon as one of them fails:
\[
\begin{aligned}
 \mathsf{Compile}={}&F_{\mathsf{gen}}\circ F_{\mathsf{par}}
       \circ F_{\mathsf{post}}\circ F_{\mathsf{tile}}\\
 &\circ F_{\mathsf{aff}}\circ F_{\mathsf{iss}}
       \circ F_{\mathsf{ext}},
\end{aligned}
\]
and its refinement follows from those of its stages.

\begin{theorem}[End-to-End Compiler Refinement]
\label{thm:end-to-end}
For source loop $L_s$ and target loop $L_t$,
\[
 \mathsf{Compile}(L_s)=\mathsf{Ok}(L_t)
 \quad\Longrightarrow\quad
 \llbracket L_t\rrbracket\Refines\llbracket L_s\rrbracket.
\]
\end{theorem}

The theorem relates the source and target loop programs and holds for
every instruction language that satisfies the interface of
Section~\ref{sec:semantics}.
\FloatBarrier

%% file: sections/evaluation.tex
\setlength{\textfloatsep}{8pt plus 2pt minus 2pt}
\setlength{\floatsep}{6pt plus 2pt minus 2pt}
\looseness=-1 We mechanize \PolCert{}, the compiler of Figure~\ref{fig:compiler-pipeline}, and its
proofs in Rocq (Coq~8.13.2).
It reuses VPL~\citep{boulme2018vpl} and the formalization shared
by the affine validator and the code generator of prior
work~\citep{li2024affine,courant2021verified}, and adds $\sim$80k lines of Rocq.
The instruction interface is
instantiated with C assignments over CompCert's memory
model~\citep{leroy2009compcert} and, in the evaluated implementation, with the
instructions of its loop front end.

Verification may restrict the optimizations of an untrusted optimizer and adds compilation time, but it also avoids the optimizer's miscompilations.
Our research questions are:
\begin{itemize}[leftmargin=*]
    \item \bf{RQ1: } How many of the optimizations of an \mbox{untrusted} optimizer does \PolCert{} retain?
    \item \bf{RQ2: } What compilation-time overhead does \PolCert{} incur, and which stages dominate it?
    \item \bf{RQ3: } Does \PolCert{} avoid the miscompilations exhibited by a common polyhedral optimizer?
\end{itemize}

\looseness=-1 \PolCert{} only uses the optimizing transformations of Pluto~\citep{bondhugula2008pluto} and validates their correctness with witnesses extracted directly from Pluto's output (Section~\ref{sec:tiling}).
By composing these validators with verified loop extraction (Section~\ref{sec:front-end}) and code generation (Section~\ref{sec:target-completion}), \PolCert{} guarantees the correctness of the full polyhedral compilation pipeline.
We have 99 benchmarks collected from PolyBench/C~4.2.1~\citep{pouchet2012polybench}, Pluto's official test suite, and classic polyhedral examples.

\subsection{Optimization Retention (RQ1)}
\label{sec:retention}

\looseness=-1 We first ask whether verification preserves the optimizations realized by
Pluto, i.e., its practical completeness. Optimization can be lost
when extraction fails, when validation rejects a legal
transformation, or when verified loop generation fails to reproduce the
transformed structure.

\looseness=-1
 To measure this, we run Pluto and \PolCert{} on the same
input for each optimization category and compare the loop structures of their
outputs.
For each benchmark, we have several variations. Each variation corresponds to a targeted optimization enabled. For instance, affine scheduling runs without tiling, which shows the schedule alone.
Auxiliary passes such as vectorization are disabled. We
consider the benchmark cases whose Pluto output exhibits the optimization, and
a case counts as \emph{retained} when \PolCert{}'s output has a matching loop structure.

\PolCert{} retains all observed effects of affine scheduling (77 of 77
benchmarks), index-set splitting (11 of 11), rectangular tiling (85 of 85),
two-level tiling (74 of 74), and diamond tiling (10 of 10). Parallelization is
retained in 65 of the 79 benchmarks parallelized by Pluto. The 14 parallelization losses occur during loop generation:
the transformations pass validation, but the \emph{verified} generator~\citep{courant2021verified} of \PolCert{} splits loops differently from Pluto's code generator: it partitions a parallel
range at statement-domain boundaries into sequentially emitted regions. The
resulting loop structure exposes less concurrency.
In total, 322 of the 336 benchmark cases are retained (95.8\%).

\looseness=-1 The completeness of validation depends on the precision of VPL's
polyhedral reasoning, which limited some optimizations during development.
Its
real-valued reasoning can produce false positives: a
polyhedron that is empty over the integers may still be nonempty over the
reals, making the downstream validator unnecessarily conservative.

Integer normalization~\citep{pugh1991omega} recovers these cases but cannot
rule out the mismatch in general, so more precise integer reasoning in VPL would
improve completeness.

\subsection{Compilation Overhead (RQ2)}
\label{sec:compilation-overhead}

\looseness=-1 To quantify the overhead introduced by \PolCert{} for its correctness
guarantees, we measure end-to-end compilation time on the
benchmarks under a fixed configuration combining
index-set splitting, affine scheduling, one-level rectangular tiling, and
parallelization. For each compiler
and benchmark, we report the median of three end-to-end runs on an Intel Xeon
Platinum 8275CL at 3.0\,GHz.
As shown in Table~\ref{tab:compilation-end-to-end},
the median additional compilation time is 0.67\,s, and
88 of the 99 benchmarks incur less than 5\,s of additional
cost. Eight benchmarks exceed 10\,s, with a maximum of
93.73\,s.

\begin{table}[t]
\centering
\small
\setlength{\tabcolsep}{3.5pt}
\renewcommand{\arraystretch}{1.0}

\caption{Compilation time on the 99 benchmarks.}
\Description{Compilation-time measurements. The first subtable reports
end-to-end wall-clock statistics for Pluto, \PolCertName, and their difference.
The second reports mean and maximum times for the major compilation stages.}
\label{tab:compilation-time}

\begin{subtable}{\linewidth}
\centering
\caption{End-to-end wall time. Pluto compiles each benchmark under the same
configuration as \PolCert{}, and $\delta$ is the per-benchmark additional time
of \PolCert{} over Pluto.}
\label{tab:compilation-end-to-end}
\begin{tabular}{@{}lrrrr@{}}
\toprule
Wall time & Mean (s) & Median (s) & 95th pct. (s) & Max (s) \\
\midrule
Pluto       & 0.424 & 0.119 & 1.869 & 6.451 \\
\PolCert{}  & 3.662 & 0.790 & 15.125 & 100.180 \\
$\delta$    & 3.239 & 0.672 & 12.786 & 93.729 \\
\bottomrule
\end{tabular}
\end{subtable}

\smallskip
\vspace{0.1in}

\begin{subtable}{\linewidth}
\centering
\caption{Stage times on the 99 benchmarks, as mean and maximum. The Pluto row
sums \PolCert{}'s calls to Pluto.}
\label{tab:compilation-breakdown}
\begin{tabular}{@{}lrr@{}}
\toprule
Stage & Mean (s) & Max (s) \\
\midrule
Pluto                           & 1.311 & 15.522 \\
$V_{\mathsf{iss}}$              & $<$0.001 & $<$0.001 \\
$V_{\mathsf{aff}}$ (in $F_{\mathsf{aff}}$)  & 0.061 & 1.529 \\
$V_{\mathsf{aff}}$ (in $F_{\mathsf{post}}$) & 0.088 & 1.543 \\
$V_{\mathsf{tile}}$              & 0.191 & 2.200 \\
$V_{\mathsf{par}}$               & 0.145 & 2.994 \\
$F_{\mathsf{gen}}$               & 1.681 & 74.163 \\
\bottomrule
\end{tabular}
\end{subtable}
\end{table}

\looseness=-1 The stage breakdown in Table~\ref{tab:compilation-breakdown} shows that the
overhead is concentrated in verified loop generation, which accounts for about
78\% of the profiled \PolCert{} time excluding Pluto, with a mean of
1.68\,s and a maximum of 74.16\,s, while the individual
validation stages are substantially smaller on average.
\looseness=-1 The cost of loop generation comes mainly from repeated projection and
partitioning of polyhedral domains when deriving loop bounds, and successive
variable eliminations can produce large intermediate constraint systems.
Empirically, validation time likewise grows with the dimension and the
dependences of a program, which require more and costlier VPL calls. Reducing
redundant polyhedral queries and improving the efficiency of VPL solving
therefore provide direct opportunities to further reduce compilation time.

\subsection{Miscompilation Detection (RQ3)}
\label{sec:miscompilation}

\looseness=-1 Beyond verified compilation, \mbox{\PolCert{}} can serve as a trusted oracle for
testing unverified polyhedral optimizers. Its validators provide correctness
checks for candidate transformations, while its verified passes provide a
golden reference for semantics-preserving transformations.
An agentic auditor that combines \PolCert{} with
differential execution found thirteen miscompilations in Pluto, all still
present in its recent release 0.13.1, and \PolCert{} avoids all of them.
The bugs are diverse and
occur at every stage (Table~\ref{tab:bugs}); we locate each at the stage where a
validator reports an error or where the outputs of Pluto and \PolCert{}
disagree.

\input{figures/bug-mixed-depth}
\begin{table}[t]
\centering
\small

\setlength{\tabcolsep}{8pt}
\renewcommand{\arraystretch}{0.95}
\setlength{\abovecaptionskip}{2pt}
\setlength{\belowcaptionskip}{0pt}
\setlength{\aboverulesep}{1.5pt}
\setlength{\belowrulesep}{1.5pt}
\caption{Pluto miscompilations by stage.}
\Description{Number of Pluto miscompilations found in each compilation stage:
two in affine scheduling, three in tiling, one in parallelization, and seven
in code generation.}
\label{tab:bugs}
\begin{tabular}{@{}lr@{}}
\toprule
Stage & Miscompilations \\
\midrule
Affine scheduling & 2 \\
Tiling & 3 \\
Parallelization & 1 \\
Code generation & 7 \\
\bottomrule
\end{tabular}
\end{table}

\looseness=-1 Overall, the bugs are corner cases in how Pluto handles dependences and
generates loops. In scheduling, tiling, and parallelization, Pluto mishandles a
dependence, so that a proposed transformation reverses it or marks a dependent
loop as parallel. In code generation, the generated loops fail to implement a
legal schedule: they reorder dependent instances, place a parallel label on a
loop that carries a dependence, or execute the wrong instances, skipping
iterations or running extra ones.

\looseness=-1 Program~\ref{prog:mixed-depth-tiling-bug} shows one such bug in rectangular
tiling. The source writes $x[1,1]$ before reading it, but Pluto's $2\times2$ tiling places the read in an earlier
tile than the write, reversing the dependence.
As the preceding affine schedule is legal, tiling introduces the violation,
and the tiling validator catches it.

%% file: figures/bug-mixed-depth.tex
\begin{figure}[t]
\captionsetup{type=lstlisting}

\begin{minipage}[t][3.3cm][t]{0.41\linewidth}
\hrule
\vspace{3pt}
\textit{Source}
\vspace{2pt}
\begin{lstlisting}[
  style=polcertprogram,
  numbers=left,
  firstnumber=1,
  frame=none,
  xleftmargin=1.5em,
  framexleftmargin=0pt
]
$x[1,1] \gets 42$
for $i=0,\ldots,3$ do
  for $j=0,\ldots,3$ do
    $y[i,j] \gets x[i,j]$
\end{lstlisting}
\vfill
\hrule
\end{minipage}
\hfill
\begin{minipage}[t][3.3cm][t]{0.56\linewidth}
\hrule
\vspace{3pt}
\textit{Target}
\vspace{2pt}
\begin{lstlisting}[
  style=polcertprogram,
  numbers=left,
  firstnumber=1,
  frame=none,
  xleftmargin=1.5em,
  framexleftmargin=0pt
]
for $I=0,1$ do
  for $J=0,1$ do
    if $I=J=1$ then
      $x[1,1] \gets 42$
    for $i=2I,2I+1$ do
      for $j=2J,2J+1$ do
        $y[i,j] \gets x[i,j]$
\end{lstlisting}
\vfill
\hrule
\end{minipage}

\caption{A rectangular-tiling miscompilation in Pluto: source program (left)
and incorrect $2\times2$ tiled output (right).}
\label{prog:mixed-depth-tiling-bug}
\Description{Side-by-side source and target loops. The source writes
x[1,1] before reading it, while the tiled target reads x[1,1] in an earlier
tile before performing the write.}
\end{figure}

%% file: sections/related-work.tex
\paragraph{Polyhedral compilation and its verification.}
\PolCert{}
verifies the main transformations of polyhedral compilation, affine
scheduling, index-set splitting, tiling, and
parallelization~\citep{bondhugula2008pluto,griebl1999oniss,barton2005generalizediss,
irigoin1988supernode,renganarayana2007multilevel,bondhugula2017diamond}, in an
end-to-end compiler.  Overlapped
tiling~\citep{zhao2019flextended} can duplicate executions, while array
expansion~\citep{feautrier1988arrayexpansion},
privatization~\citep{tu1993arrayprivatization}, and
reductions~\citep{redon1994reductions} change memory accesses; \PolCert{}'s
validators do not cover them.  Fixed-width
overflow likewise requires separate treatment, addressed through
validation~\citep{cuervo2012overflow} or runtime
guards~\citep{doerfert2017optimistic}.
\looseness=-1 Vericert~\citep{herklotz2021vericert,herklotz2024hyperblock} provides a verified
HLS compiler and a verified validator for hyperblock scheduling;
Capla~\citep{melquiond2024capla} provides a verified compiler for
computer-algebra libraries, and VLIM~\citep{turner2026vlim} adds verified loop
interchange for matrix multiplication.

\looseness=-1 Prior work validates loop transformations by checking dependence preservation~\citep{zuck2005looptv,namjoshi2016loopy,bao2016polycheck}
or symbolic equivalence~\citep{pouchet2024hls,yin2025hec,tucker2026peqc}.  These validators are
not mechanically verified and are limited to sequential
programs~\citep{zuck2005looptv,namjoshi2016loopy}, concrete problem
sizes~\citep{bao2016polycheck,pouchet2024hls}, or predefined loop
patterns~\citep{yin2025hec}.  VPL~\citep{boulme2018vpl} supplies certified polyhedral operations used by the
mechanized affine validator~\citep{li2024affine} and sequential code
generator~\citep{courant2021verified}, which share one formalization.

\paragraph{Compiler verification and validation.}
CompCert pioneered verified compilation using compositional simulation
proofs~\citep{leroy2009compcert}.  Translation
validation~\citep{necula2000translation} keeps search-intensive optimization
outside the proof; CompCert applies it to instruction
scheduling~\citep{tristan2008scheduling} and register
allocation~\citep{rideau2010regalloc}.  Later verified validators cover
superblock scheduling~\citep{six2022superblock} as well as lazy code motion and
strength reduction~\citep{gourdin2023blocksim}.
Alive2 instead uses SMT to validate LLVM transformations, but its checker is
unverified and its loop analysis is bounded~\citep{lopes2021alive2}.

\paragraph{Verification of tensor programs.}
Tensor programs express matrix computations in mathematical form before
lowering to imperative loop nests, the level at which \PolCert{}
operates.
TensorRight~\citep{arora2025tensorright} uses SMT to validate tensor-graph
rewrites, while ATL~\citep{liu2022verifiedscheduling,
liu2024verifiedtensorcompiler,liu2026sparsetensor} proves tensor-level scheduling rewrites.
HalideTV~\citep{clement2022halidetv} and MLIR
validators~\citep{bang2022mlirtv,wang2024mlirtv} use solver-aided checks across
tensor-to-imperative lowering; Tenspiler~\citep{qiu2024tenspiler} validates the
translation of imperative programs into equivalent tensor expressions.

%% file: sections/conclusion.tex
\PolCert{} is an end-to-end verified polyhedral compiler for affine loop
nests. Its validators check index-set splitting, affine scheduling, tiling, and
parallelization against one principle, the same instances under the same
dependences, by structural checks and emptiness tests of polyhedra. Together
with verified loop extraction and generation, they yield an end-to-end
refinement theorem parameterized by the instruction language. Evaluated with Pluto,
\PolCert{} retains most optimizations at a median extra cost of 0.7\,s while exposing
thirteen miscompilations in Pluto.

The theorem assumes overflow-free evaluation of loop bounds and indices,
and the validators reject transformations that duplicate executions or change
memory accesses. Future work will lift these restrictions and integrate this
loop-to-loop compiler into verified compilers for C, numerical computation, and
high-level synthesis.

%% file: sections/ai-use.tex
We used OpenAI Codex and Anthropic Claude to generate parts of the
\PolCert{} implementation and its Rocq proofs, and as the agentic auditor that
found the Pluto miscompilations of Section~\ref{sec:evaluation}. Rocq checks
all proofs. The authors checked the artifact and take full responsibility for the
claims of this paper, including the generated code and proofs.